\documentclass[a4paper,USenglish,cleveref]{lipics-v2021}
\newcommand{\ReadingCopy}{}
\usepackage{amsmath,amssymb,mathtools}
\usepackage{booktabs}
\usepackage{dsfont}
\usepackage{tikz}
\usetikzlibrary{arrows.meta,positioning,fit,backgrounds}
\usetikzlibrary{decorations.pathmorphing}
\newcommand{\MaxCC}{\textnormal{\textsc{MaxCC}}}
\newcommand{\MaxCut}{\textnormal{\textsc{MaxCut}}}
\newcommand{\MaxSAT}{\textnormal{\textsc{Max-SAT}}}
\newcommand{\maxsat}{\textsc{Max-SAT}}
\newcommand{\emaxsat}{\textnormal{\textsc{Exact Max-2-SAT}}}
\newcommand{\colour}{\operatorname{color}}
\newcommand{\OPT}{\operatorname{OPT}}
\newcommand{\ALG}{\operatorname{ALG}}
\newcommand{\E}{\mathbb E}
\newcommand{\Bcal}{\mathcal B}
\newcommand{\ind}{\mathds{1}}
\definecolor{edgeblue}{RGB}{32,83,137}
\definecolor{edgered}{RGB}{166,48,48}
\definecolor{softgray}{RGB}{239,242,246}
\tikzset{block/.style={draw=black!75,rounded corners=2pt,fill=softgray,minimum width=10mm,minimum height=7mm},element/.style={circle,draw=black!75,fill=white,minimum size=6mm,inner sep=1pt},blueedge/.style={draw=edgeblue,line width=.8pt},rededge/.style={draw=edgered,thick,line width=.8pt}}
\title{Randomized Online MAX-SAT Cannot Beat\texorpdfstring{ $3/4$}{ 3/4}\texorpdfstring{\\}{ } Even with Full Clause Information}
\titlerunning{Randomized Online MAX-SAT with Full Clause Information}
\author{Ali Karim Lalani}
{Department of Computer Science, University of Toronto, Toronto, Canada}
{ali@cs.toronto.edu}
{https://orcid.org/0009-0003-4430-2449}
{}
\authorrunning{A. K. Lalani}
\Copyright{Ali Karim Lalani}
\ccsdesc[500]{Theory of computation~Online algorithms}
\keywords{Online maximum satisfiability, input models, competitive analysis, oblivious adversary, Maximum Colored Cut}
\hideLIPIcs
\begin{document}
\hypersetup{pdfsubject={Online maximum satisfiability}}
\raggedbottom
\ifdefined\ReadingCopy\nolinenumbers\fi
\maketitle
\ifdefined\ReadingCopy\nolinenumbers\fi
\begin{abstract}
We study online MAX-SAT with full clause information, where the algorithm receives all clauses containing each incoming variable. We prove that no randomized algorithm in this model can beat $3/4$
against an oblivious adversary. Algorithms given less information
already achieve this ratio, so our upper bound settles the optimal
competitive ratio. The upper bound holds even if the algorithm
knows in advance the total clause weight, the order in which the variables will arrive, and that the formula is satisfiable. Our proof introduces an online version of Soto’s Maximum Colored Cut problem and reduces it to online EXACT MAX-2-SAT.
\end{abstract}
\section{Introduction}
In this paper we consider the maximum satisfiability problem
(\MaxSAT), where we seek a truth assignment maximizing the total
weight of satisfied clauses.  Although \MaxSAT\ is usually studied offline, where $3/4$-approximations are known~\cite{Yannakakis,GoemansWilliamsonLP} and semidefinite
programming surpasses this ratio~\cite{GoemansWilliamsonSDP},
several of its combinatorial approximation algorithms can also be viewed
as online algorithms. In the online setting, variables arrive
one at a time and the algorithm must irrevocably assign the incoming variable
before the next one arrives. 

It is natural to ask whether revealing more information with each incoming variable can improve the competitive ratio. We
follow the input models of Pe{\~n}a and Borodin~\cite{PenaBorodin}:
at the most basic level the algorithm receives clause names and
weights together with the signs of the incoming variable's
occurrences, and successive models add the clause lengths (Model~1),
the names of the other variables (Model~2), and finally their signs
(Model~3). Model~3 reveals each incoming variable's clauses in full,
hence the term \emph{full clause information}. Note this model does not reveal
the entire formula, since a clause containing only future variables
may still be unknown.

The deterministic case is well understood. Johnson's greedy algorithm~\cite{Johnson} uses only Model-1 information,
and the analysis of Chen, Friesen, and Zheng~\cite{ChenFriesenZheng} showed that its ratio
is exactly $2/3$. The limitation is not specific to Johnson's algorithm, since
a simple example given by Poloczek et al.~\cite{PSWZ} shows
that no deterministic online algorithm can exceed $2/3$. Because the clause that   
defeats the algorithm involves only a future variable, it remains
hidden even in Model~3, so the bound holds there too
(Section~\ref{sec:input-models}).

Randomization allows online algorithms to improve on the
deterministic bound, as shown by Poloczek and
Schnitger~\cite{PoloczekSchnitger}, who gave an algorithm achieving
a competitive ratio of $3/4$. Van Zuylen~\cite{VanZuylen} gave a
simpler algorithm with the same ratio. Buchbinder et al.~\cite{BFNS}
also obtained a linear-time $3/4$ algorithm through submodular maximization, and these approaches were developed
further by Poloczek et al.~\cite{PSWZ}. These algorithms can be implemented in Model~1, so a competitive ratio of $3/4$ can be attained in all of Models 1–3.

Allowing a second pass over the input, Poloczek et al.~\cite{PSWZ}
also obtain a deterministic $3/4$-approximation.
Poloczek and Williamson~\cite{PoloczekWilliamsonExperimental}
show experimentally that this algorithm produces solutions close to
the best known on benchmark instances at low computational cost.

In the one-pass online setting, Poloczek~\cite{PoloczekBounds} proved a matching upper bound of $3/4$
in Model~2, and hence in Model~1. His argument relies
on concealing the signs of future literals, so it doesn't
apply here where the algorithm receives each incident clause in
full. It remained open whether the additional Model~3 information
permits a competitive ratio greater than $3/4$.

\subsection{Our Results}

We resolve this by proving a matching upper bound
in Model~3. Our main result is:

\begin{theorem}\label{thm:sat-main}
The optimal randomized competitive ratio for online \MaxSAT\
in Input Model~3 against an oblivious adversary is $3/4$.
The upper bound holds even for satisfiable, unweighted \emaxsat{} formulas, and even if
the algorithm knows in advance the variable arrival order, the total
clause weight $W_\varphi=\sum_{C\in\varphi}w_C$, and that all clauses can be satisfied simultaneously.

\end{theorem}
The $3/4$ upper bound is also formalized in Lean~4.\footnote{The
formalization and build instructions are available at
\url{https://github.com/AliKarimLalani/maxsat-model3-lean}.}

Thus, Models~2 and~3 have the same optimal randomized competitive
ratio. This answers the separation question of Pe{\~n}a and
Borodin~\cite[Section 6]{PenaBorodin} in the negative for one-pass randomized online
algorithms.

More specifically, online $\MaxSAT$ is inherently hard: even when an incoming variable's clauses are revealed in full, the extra information yields no advantage and $3/4$ cannot be beaten.

Table~\ref{tab:ratios} summarizes the bounds.

\begin{table}[htbp]
\centering
\begin{tabular}{@{}lccc@{}}
\toprule
Input model & Deterministic & Randomized Online (prior) & This paper\\
\midrule
Model 1 & $2/3$ & $3/4$ (tight) & ---\\
Model 2 & $2/3$ & $3/4$ (tight) & ---\\
Model 3 & $2/3$ & $[3/4,\,1]$
        & $\boldsymbol{3/4}$ \textbf{(tight)}\\
\bottomrule
\end{tabular}
\caption{Competitive ratios for online \MaxSAT\ in Models~1--3.}
\label{tab:ratios}
\end{table}
We prove Theorem~\ref{thm:sat-main} by reduction from an online
version of Maximum Colored Cut~\cite{Soto}, which turns a bound of $1/2$ there
into the bound of $3/4$ here. It boils down to showing that $1/2$
cannot be beaten when each vertex arrives with all of its incident
edges and their colors.

Section~\ref{sec:models} defines the models and Maximum Colored
Cut, and Section~\ref{sec:reduction} gives the reduction.
We use Yao's principle~\cite{Yao} to prove the randomized upper bound in
Theorem~\ref{thm:cc-main}. Section \ref{sec:distribution} defines
the hard distribution and Section~\ref{sec:analysis} gives the analysis.

\paragraph*{Acknowledgments.}
The author would like to thank Allan Borodin for his encouragement, insight, guidance, and helpful comments on this manuscript.

\paragraph*{Statement on AI use.}
The result in this paper was obtained through extended conversations between the author and ChatGPT Astra, which supplied the main ideas and proof strategies. The author studied these ideas in detail, verified and understood every proof, and simplified the analysis. The author presented the result and the proof at the University of Toronto on
November 11, 2026.\footnote{Slides from the talk are available at
\url{https://www.cs.toronto.edu/~ali/MAXSAT_Model3_Nov11.pdf}.} The author also provided more citations
to give appropriate credit to prior work.
The paper reflects the author's own understanding,
and the author takes full responsibility for every claim, proof,
and citation. ChatGPT in Pro thinking mode generated the Lean~4 formalization. ChatGPT Astra was used to generate the figures, Claude Opus was used to edit the manuscript for grammar and clarity.

\section{Preliminaries}\label{sec:models}
\subsection{Online MAX-SAT and Competitive Analysis}
A literal is a Boolean variable $z$ or its negation $\neg z$, and a clause is a disjunction of literals. A weighted \MaxSAT\ instance is a finite collection $\varphi$ of nonempty clauses, each with a name and a nonnegative weight $w_C$. We assume that each clause contains at most one literal of each variable. Distinct copies of the same clause, when allowed, have different names.

For an assignment $\mathbf{b}$ of truth values in $\{0,1\}$, define the satisfied clause weight and the offline maximum by
\[
 F_\varphi(\mathbf{b})=\sum_{C\in\varphi}w_C\ind[\mathbf{b}\text{ satisfies }C],
 \qquad \OPT(\varphi)=\max_{\mathbf{b}} F_\varphi(\mathbf{b}).
\]
Write $W_\varphi=\sum_{C\in\varphi}w_C$ for the total clause weight. A formula is satisfiable if all its clauses can be satisfied simultaneously; then $\OPT(\varphi)=W_\varphi$. We call \emaxsat{} the restriction in which every clause contains exactly two distinct variables.

An online input $I=(\varphi,\pi)$ consists of a formula $\varphi$
and an ordering $\pi$ in which the variables are presented one at a time. For each incoming variable, the online algorithm receives some information (depending on the input model) and must irrevocably assign it before the next variable arrives.
We work with an \emph{oblivious adversary}, which has to come up with the input sequence in advance
before any requests are served by the online algorithm.

For an algorithm $A$, let $F(A,I)$ denote the total weight of
clauses satisfied by its assignment on input $I$, and write
$\OPT(I)=\OPT(\varphi)$. The competitive ratio of $A$ is
\begin{equation}
    \rho(A)
    =
    \inf_{I:\,\OPT(I)>0}
    \frac{\mathbb{E}[F(A,I)]}{\OPT(I)},
\end{equation}
where the expectation is over the algorithm's random choices.
We say that the algorithm $A$ is $r$-competitive if $\rho(A)\ge r$.

\subsection{Input Models}\label{sec:input-models}
Following Pe{\~n}a and Borodin~\cite{PenaBorodin},
we consider four input models in increasing order of the
information supplied with each incoming variable. Each model
includes all information supplied by the preceding model.

\medskip
\begin{description}
\setlength{\itemsep}{0.3\baselineskip}
\item[Model 0.] The names and weights of the clauses containing
the incoming variable, and its sign in each clause.
\item[Model 1.] In addition, the length of each clause.
\item[Model 2.] In addition, the names of the other variables
in each clause, but not their signs.
\item[Model 3.] In addition, the signs of those other variables.
Thus, the algorithm receives all clauses containing the
incoming variable in full.
\end{description}
\medskip
 In our numbering, Poloczek et al.~\cite{PSWZ} work with Model-2
information, for both deterministic and randomized algorithms. As we show below, their $2/3$ upper bound for deterministic online algorithms (in Model~2) also holds in Model~3.

\begin{theorem}[adapted from {\cite[Remark~4.2]{PSWZ}}]\label{thm:det-maxsat}
Every deterministic online \MaxSAT\ algorithm in Model~3 has
competitive ratio at most $2/3$, even on satisfiable,
unweighted formulas.
\end{theorem}

\begin{proof}
Fix a deterministic algorithm $A$. In this proof we use an adaptive online
adversary, whose choices can be determined in advance because
$A$ is deterministic. All clauses have unit weight.
Present $x$ first with the clauses
\[
 (x\vee\neg y),\qquad (\neg x\vee y),
\]
which is equivalent to $x=y$. If $A$ assigns $x=0$, add the
clause $(y)$. Otherwise, add $(\neg y)$. This clause is unknown
when $x$ arrives because it contains only $y$. Whatever value
$A$ assigns to $y$, at least one clause is false, whereas an
offline assignment satisfies all three. Hence
\[
 F(A,I)\le 2,\qquad \OPT(I)=3,\qquad \rho(A)\le\frac23.
 \qedhere
\]
\end{proof}

\subsection{Maximum Colored Cut}
\emph{Maximum Colored Cut} (MaxCC), introduced by Soto~\cite{Soto}, generalizes $\MaxCut$ by allowing both red and blue edges.
We are given a finite simple graph $G=(V,E)$ with
$E=\mathsf{R}\sqcup\mathsf{B}$ and nonnegative edge weights
$w:E\to\mathbb{R}_{\ge 0}$. The edges in $\mathsf{R}$ are red and
those in $\mathsf{B}$ are blue. The goal is to find a partition
$V=V_-\mathbin{\sqcup}V_+$ maximizing the total weight
of red edges crossing the partition and blue edges staying
within either part.
For a given partition, we say that a red edge is \emph{good}
if its endpoints lie in different parts, and that a blue edge
is \emph{good} if its endpoints lie in the same part. All other
edges are called \emph{bad}. Thus, MaxCC asks for a partition
maximizing the total weight of good edges. When $\mathsf{B}=\varnothing$,
this is just $\MaxCut$.

Represent a partition by assigning each vertex a sign
$x_v\in\{-1,+1\}$, with $x_v=-1$ for $v\in V_-$ and
$x_v=+1$ for $v\in V_+$. The total weight of good edges is
\begin{equation}\label{eq:objective}
 P_G(x)=\sum_{\{u,v\}\in \mathsf{R}}w_{\{u,v\}}\ind[x_u\ne x_v]
       +\sum_{\{u,v\}\in \mathsf{B}}w_{\{u,v\}}\ind[x_u=x_v].
\end{equation}
Write $W=\sum_{e\in E}w_e$ and $\mathrm{OPT}(G)=\max_x P_G(x)$.
We call an instance \emph{perfectly satisfiable} if there is
a partition such that every edge is good, so that $\mathrm{OPT}(G)=W$.

\begin{example}\label{ex:maxcc}
Consider the graph in Figure~\ref{fig:maxcc-example}. The partition
$V_+=\{a,c\}$ and $V_-=\{b,d\}$ makes all four outer edges
good, while the blue edge $\{a,d\}$ is bad. Its payoff is
$2+2+3+3=10$, which is optimal since the triangle $a,c,d$ must have at least one bad edge.

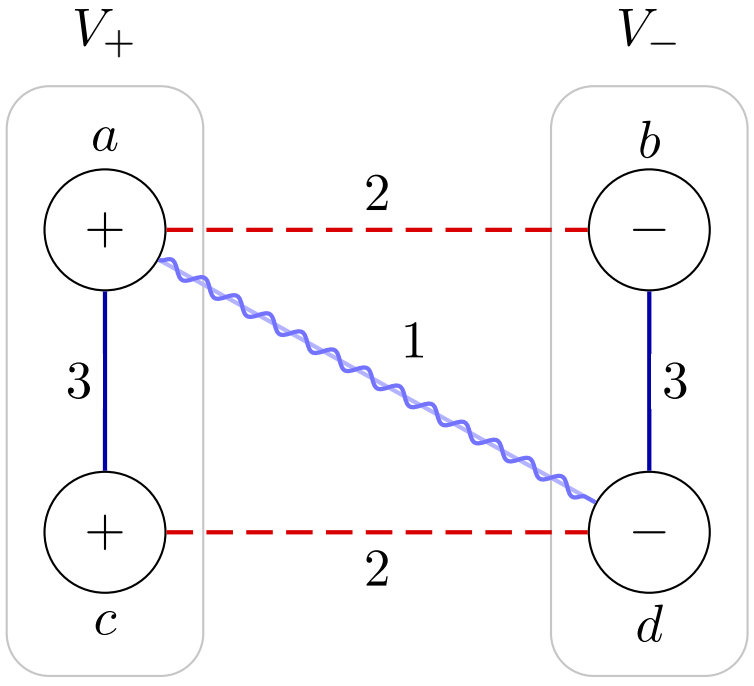
\begin{figure}[htbp]
\centering
\begin{tikzpicture}[
    vertex/.style={
        circle, draw, fill=white,
        minimum size=8mm, inner sep=0pt
    },
    weight/.style={fill=white, inner sep=2pt},
    rededge/.style={draw=red!75!black, thick},
    blueedge/.style={draw=blue!65!black, thick}
]
    \draw[gray!45, rounded corners=8pt]
        (-0.65,-0.95) rectangle (0.65,2.95);
    \draw[gray!45, rounded corners=8pt]
        (2.95,-0.95) rectangle (4.25,2.95);

    \node at (0,3.3) {$V_+$};
    \node at (3.6,3.3) {$V_-$};

    \node[vertex] (a) at (0,2) {$+$};
    \node[vertex] (b) at (3.6,2) {$-$};
    \node[vertex] (c) at (0,0) {$+$};
    \node[vertex] (d) at (3.6,0) {$-$};

    \node at (0,2.6) {$a$};
    \node at (3.6,2.6) {$b$};
    \node at (0,-0.6) {$c$};
    \node at (3.6,-0.6) {$d$};

    \draw[draw=blue!30, thick]
    (a) -- node[] {} (d);

   \draw[draw=red!85!black, thick, dash pattern=on 5pt off 2.5pt]
  (a) -- node[midway, above] {$2$} (b);
\draw[draw=red!85!black, thick, dash pattern=on 5pt off 2.5pt]
  (c) -- node[midway, below] {$2$} (d);
\draw[draw=blue!55, thick, decorate,
      decoration={snake, amplitude=1.2pt, segment length=7pt}]
  (a) -- node[midway, above right=1pt] {$1$} (d);

    \draw[blueedge]
        (a) -- node[weight, left] {$3$} (c);
    \draw[blueedge]
        (b) -- node[weight, right] {$3$} (d);

\end{tikzpicture}
\caption{An optimal partition with payoff $10$. Red edges are dashed,
the two good blue edges are solid, and the only bad edge is the
wavy blue edge $\{a,d\}$.}
\label{fig:maxcc-example}
\end{figure}
\end{example}

\paragraph*{Online MaxCC.}

We now define an online version of MaxCC in what we call the \emph{full-incidence
vertex-arrival model}. An input $I=(G,\pi)$ consists of a
weighted red/blue graph $G$ and an arrival order
$\pi=(v_1,\ldots,v_n)$ of its vertices. When $v_t$ arrives,
the algorithm learns all its neighbors, together with the
color and weight of every incident edge, including edges
to vertices that have not yet arrived.\footnote{In many online graph problems, an
arriving vertex reveals only its edges to vertices that have already
arrived.} More formally, for each $v\in V$, let $\mathcal{N}(v):=\{u\in V \mid \{u,v\}\in E\}$ denote
its neighborhood. At time $t$, the algorithm receives the item
\[
\left(v_t;\,\left\{
  \bigl(u,\colour{}(\{u,v_t\}),w_{\{u,v_t\}}\bigr) \mid u\in \mathcal{N}(v_t)
\right\}\right).
\]
The set $\mathcal{N}(v_t)$ includes
neighbors that have yet to arrive. The algorithm must then
irrevocably choose $x_{v_t}\in\{-1,+1\}$ before the next
vertex arrives.

\begin{example}\label{ex:full-incidence}
To instantiate the model, consider the following example: Suppose $v$ arrives after $u_1,u_2$ but before $z_1,z_2$,
as shown in Figure~\ref{fig:full-incidence}. Let's say the algorithm
has already assigned $x_{u_1}=+1$ and $x_{u_2}=-1$.
On arrival, $v$ reveals all four incident edges (including
those to $z_1,z_2$). Assigning $x_v=-1$ makes both edges to
$u_1,u_2$ good, whereas assigning
$x_v=+1$ makes both bad. Whether the edges to $z_1,z_2$ are
good or bad depends on the signs chosen when those
vertices arrive.

\begin{figure}[htbp]
\centering
\begin{tikzpicture}[
    vertex/.style={
        circle, draw, fill=white,
        minimum size=8mm, inner sep=0pt
    },
    weight/.style={fill=white, inner sep=1pt},
    rededge/.style={draw=red!75!black, thick},
    blueedge/.style={draw=blue!65!black, thick}
]
    \node at (-3,1.85) {Already assigned};
    \node at (0,1.85) {Arriving now};
    \node at (3,1.85) {Not yet arrived};

    \node[vertex, label=left:$u_1$]
        (u1) at (-3,0.9) {$+$};
    \node[vertex, label=left:$u_2$]
        (u2) at (-3,-0.9) {$-$};

    \node[vertex, thick, minimum size=10mm]
        (v) at (0,0) {$v$};

    \node[vertex, label=right:$z_1$]
        (z1) at (3,0.9) {};
    \node[vertex, label=right:$z_2$]
        (z2) at (3,-0.9) {};

   \draw[draw=red, thick, dashed]
  (u1) -- node[midway, above] {$2$} (v);

\draw[blueedge]
    (u2) -- node[weight, below=4pt] {$1$} (v);
\draw[blueedge]
    (v) -- node[weight, above=4pt] {$3$} (z1);
\draw[draw=red, thick, dashed]
    (v) -- node[weight, below=4pt] {$2$} (z2);

    \draw[->, gray] (v.south) -- (0,-1.35);
    \node[align=center] at (0,-1.85)
        {Choose $x_v\in\{-1,+1\}$\\irrevocably};
\end{tikzpicture}
\caption{The arrival of $v$ in the full-incidence
model. Red edges are dashed,
blue edges are solid.}
\label{fig:full-incidence}
\end{figure}
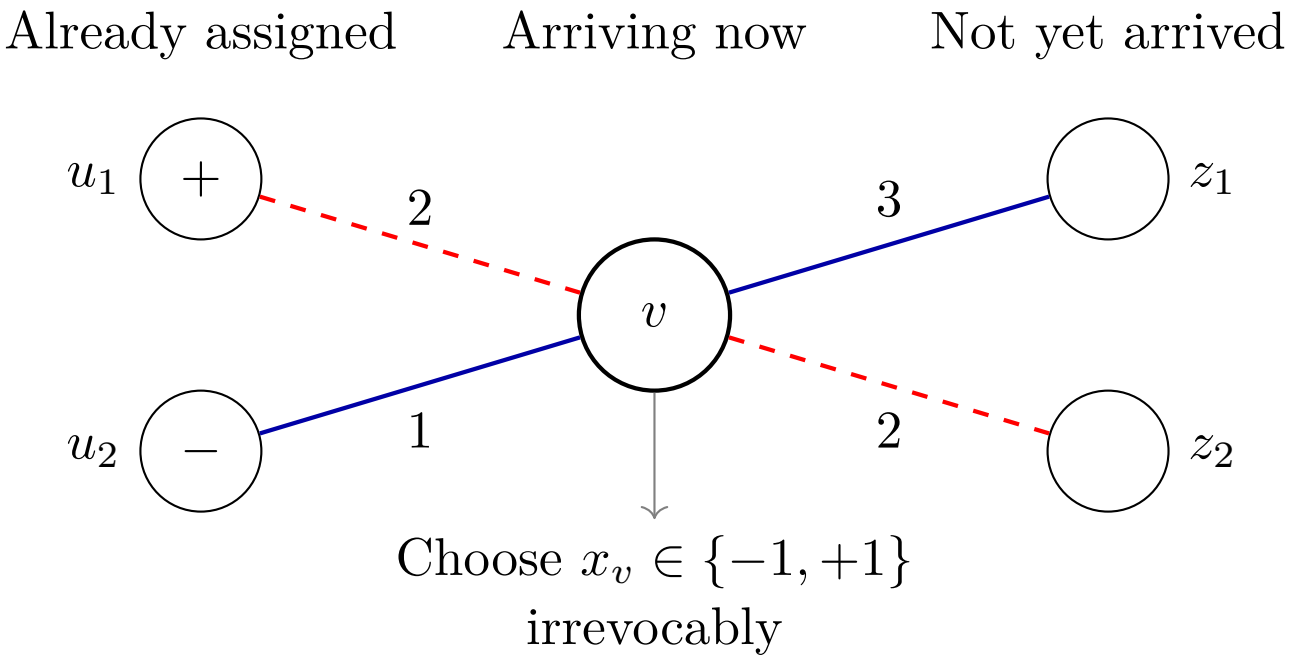
\end{example}

For an algorithm $A$, write $P_A(I)$ for the total weight
of good edges in its final partition. 
The randomized
competitive ratio of $A$ is
\[
    \rho(A)
    = \inf_{\substack{I=(G,\pi)\\ \mathrm{OPT}(I)>0}}
      \frac{\mathbb{E}[P_A(I)]}{\mathrm{OPT}(I)},
\]
where the expectation is over the algorithm's random choices.
We again consider an \emph{oblivious adversary}, which generates $G$ and $\pi$
in advance before any requests are served by the online algorithm. 

We prove the following tight bound for online MaxCC.

\begin{theorem}\label{thm:cc-main}
The optimal randomized competitive ratio for full-incidence
online \MaxCC\ against an oblivious adversary is $1/2$.
The upper bound holds even on perfectly satisfiable,
connected, simple, unweighted, bipartite graphs, and even
if the algorithm knows the underlying uncolored graph,
the arrival order, and that the instance is perfectly
satisfiable.
\end{theorem}

 \section{Reducing Online MaxCC to Online MAX-SAT}\label{sec:reduction}

In this section we show that Theorem~\ref{thm:cc-main} implies
Theorem~\ref{thm:sat-main} by reducing \textsc{MaxCC} to \maxsat{}.

Given a randomized algorithm $A$ in Model~3, we construct a \textsc{MaxCC} algorithm $M$ that
presents each arriving vertex $v$ to $A$ as a Boolean variable $z_v$ and
uses the truth value given by $A$ to decide which part to put $v$ in. If
$A$ achieved a competitive ratio greater than $3/4$, then $M$ would
achieve a ratio greater than $1/2$ on perfectly satisfiable instances,
contradicting Theorem~\ref{thm:cc-main}.

Our reduction generalizes Yannakakis's classical reduction from \MaxCut{} to
\emaxsat{}~\cite{Yannakakis} in an online fashion. When a vertex $v$
arrives, $M$ must use the information available at that point to give
$A$ every clause containing $z_v$ in full, as Model~3 requires. In the
reduction, each edge $\{u,v\}$ becomes two clauses with variables $z_u$ and $z_v$
whose signs depend on its color: a blue edge gives clauses encoding
$z_u = z_v$, and a red edge gives clauses encoding $z_u \neq z_v$. In the
full-incidence model, $M$ sees the color of every edge incident to $v$,
including edges to vertices that have yet to arrive, so it can write
down every clause containing $z_v$ in full (so including the signs of variables
that have not arrived).

\paragraph*{The Simulation.}

\begin{figure}[htbp]
\centering
\begin{tikzpicture}[
    vertex/.style={circle, draw, minimum size=7mm, inner sep=0pt},
    blueedge/.style={draw=blue!65!black, thick},
    rededge/.style={draw=red!75!black, thick}
]
    \node[vertex] (ub) at (0,0) {$u$};
    \node[vertex] (vb) at (2.6,0) {$v$};
    \draw[blueedge] (ub) -- node[above=2pt, text=black] {$w_e$} (vb);
    \node[text=blue!65!black] at (1.3,0.75) {};

    \draw[->] (3.2,0) -- (4.4,0);
    \node[align=center] at (5.9,0)
        {$(z_u \lor \neg z_v)$\\[3pt]
         $(\neg z_u \lor z_v)$};

    \node[vertex] (ur) at (0,-1.8) {$u$};
    \node[vertex] (vr) at (2.6,-1.8) {$v$};
    \draw[rededge,dashed] (ur) -- node[above=2pt, text=black] {$w_e$} (vr);
    \node[text=red!75!black] at (1.3,-1.05) {};

    \draw[->] (3.2,-1.8) -- (4.4,-1.8);
    \node[align=center] at (5.9,-1.8)
        {$(z_u \lor z_v)$\\[3pt]
         $(\neg z_u \lor \neg z_v)$};
\end{tikzpicture}
\caption{Each edge $e$ gives rise to two clauses. The clauses of a
  blue edge express $z_u = z_v$ while those of a red edge express
  $z_u \neq z_v$.}
\label{fig:edge-encoding}
\end{figure}
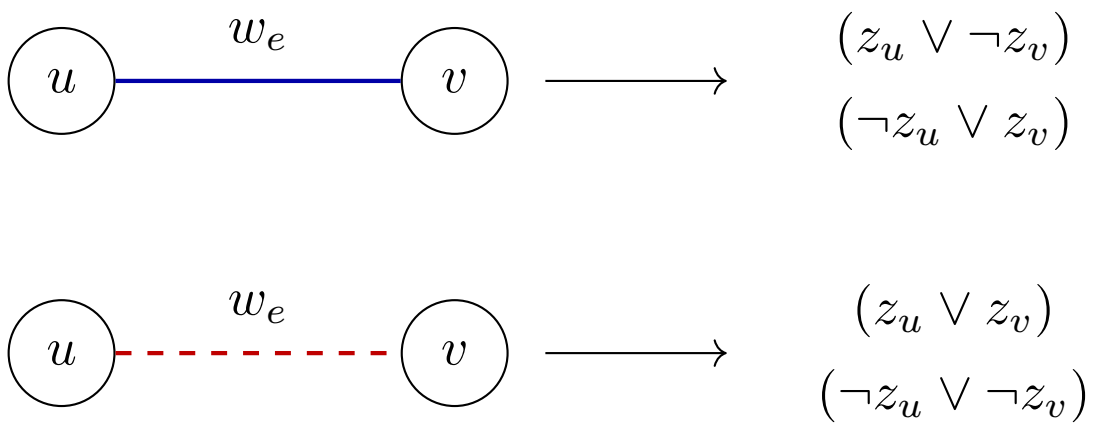

Given a \textsc{MaxCC} input $I=(G,\pi)$, we introduce a Boolean
variable $z_v$ for each vertex $v$. We replace each edge $e=\{u,v\}$
by the two clauses shown for its color in Figure~\ref{fig:edge-encoding},
giving each clause weight $w_e$. Call the resulting formula
$\varphi_G$, and make the variables arrive in the same order $\pi$ as the
corresponding vertices.

Suppose a vertex $v$ arrives. To simulate the arrival of $z_v$, the
\textsc{MaxCC} algorithm $M$ must give the Model~3 algorithm $A$ every
clause containing $z_v$, with its name, its weight, and both literals.
For each edge $e=\{u,v\}$ incident to $v$, the full-incidence model
gives $M$ the name of $u$ and the color and weight of $e$. The color
determines the signs of $z_u$ and $z_v$ in the two clauses, so $M$ can
write down both clauses in full even if $u$ has yet to arrive.

Now $M$ hands off $z_v$ and these clauses to $A$. If $A$ sets
$z_v=0$, then $M$ sets $x_v=-1$, and if $A$ sets $z_v=1$, then
$M$ sets $x_v=+1$. This assignment is irrevocable and is made before
the next vertex arrives. Since the variables arrive in order $\pi$
and $A$ receives exactly the clauses containing each arriving
variable, this simulates $A$ on the fixed Model~3 input
$(\varphi_G,\pi)$.

Every edge contributes its weight once to the
\maxsat{} payoff, and every good edge contributes it a second time.

\begin{lemma}\label{lem:encoding-payoff}
Let $\mathbf{b}$ be a truth assignment to the variables of $\varphi_G$, and let
  $x$ place each vertex $v$ in $V_+$ if $z_v$ is true and in $V_-$
  otherwise. Then
  \[
    F_{\varphi_G}(\mathbf{b}) = W + P_G(x)
    \qquad\text{and}\qquad
    \mathrm{OPT_{MAXSAT}}(\varphi_G) = W + \mathrm{OPT_{MaxCC}}(G).
  \]
  In particular, if $G$ is perfectly satisfiable, then $\varphi_G$ is
  satisfiable and $\mathrm{OPT_{MAXSAT}}(\varphi_G) = 2W$.
\end{lemma}

\begin{proof}

  Consider an edge $e = \{u,v\}$. If $e$ is blue, both of its clauses are
  satisfied when $z_u$ and $z_v$ have the same value, and exactly one is
  satisfied otherwise. If $e$ is red, both are satisfied when $z_u$ and
  $z_v$ have different values, and exactly one otherwise. In each case
  both clauses are satisfied when $e$ is good and exactly one when $e$ is
  bad, so $e$ contributes $w_e$, plus a further $w_e$ if it is good.
  Summing over $E$ gives the first identity.

Since every partition arises from exactly one assignment, maximizing the first identity over all assignments gives the second. If $G$ is perfectly satisfiable,
a partition making every edge good gives an assignment satisfying all
clauses of $\varphi_G$, whose total weight is $2W$.
\end{proof}

Let $\mathbf{b}$ be the assignment produced by $A$ on
$(\varphi_G,\pi)$, and let $x$ be the corresponding partition
produced by $M$ on $(G,\pi)$. By the lemma, on perfectly satisfiable graphs,

\begin{equation}\label{eq:sat-ratio}
\frac{\E[F_{\varphi_G}(\mathbf{b})]}
     {\mathrm{OPT}_{\mathrm{MAXSAT}}(\varphi_G)}=\frac{W+\E[P_G(x)]}{W+\mathrm{OPT}_{\mathrm{MaxCC}}(G)}
=\frac{W+\E[P_G(x)]}{2W}
=
\frac12+\frac12
\frac{\E[P_G(x)]}{\mathrm{OPT}_{\mathrm{MaxCC}}(G)}.
\end{equation}

\begin{proof}[Proof of Theorem~\ref{thm:sat-main}, assuming Theorem~\ref{thm:cc-main}]
Suppose that a randomized Model 3 algorithm has competitive ratio at least $3/4+\varepsilon$ for some $\varepsilon>0$. Its $\MaxCC$ simulator would on every perfectly satisfiable graph have by ~\eqref{eq:sat-ratio} a ratio of at least $1/2+2\varepsilon$, contradicting Theorem~\ref{thm:cc-main}.

Observe that the graphs in Theorem~\ref{thm:cc-main} give satisfiable,
unweighted \textsc{Exact Max-2-SAT} formulas. Since $M$ knows the
uncolored graph, the arrival order, and that $G$ is perfectly
satisfiable, it can supply $A$ with all the advance information
in Theorem~\ref{thm:sat-main}, including the total clause weight
$W_{\varphi_G}=2|E|$.

The $3/4$ lower bound comes from the algorithms
discussed in Section~1, which need only Model~1 information.\end{proof}

It remains to prove Theorem~\ref{thm:cc-main}. We do so by constructing
a family of distributions over perfectly satisfiable graphs in
Section~\ref{sec:distribution} and showing in Section~\ref{sec:analysis}
that every deterministic online algorithm makes at most a
$1/2+o(1)$ fraction of the edges good in expectation.
Yao's principle then gives us the randomized upper bound.

\section{The Hard Distribution}\label{sec:distribution}

In this section, we construct for each $L \geq 1$ a distribution $\mathcal{D}_L$ over perfectly satisfiable graphs: we first fix a graph $G_L$ together with an arrival order on its vertices, then color its edges randomly (though \textbf{not independently}).

Consider a vertex $v$ that has been assigned a sign, and let $u$ be a neighbor of $v$ that has not yet arrived. We say that the edge $\{u,v\}$ \emph{votes} for the sign of $u$: a blue edge votes for $x_u = x_v$, and a red edge votes for $x_u = -x_v$. Thus the edge is good if and only if $u$ receives the sign it is voted for. Observe that a vertex arriving after several of its neighbors may receive conflicting votes, in which case the algorithm can make good only the edges on the side it chooses. In our construction, every point vertex arrives after all of its neighbors, and the colors are chosen so that on average, the majority among its $L$ votes wins by only $O(\sqrt{L})$.

\subsection{The Graph and Arrival Order}

We construct a bipartite graph $G_L$ for each integer $L\ge 1$. Set
$N = 4^{L-1}$ and write $[N] = \{1,\dots,N\}$. We use the following standard construction, known as the
\emph{(point-block) incidence graph} or \emph{Levi graph}~\cite{Coxeter1950}.

\begin{definition}[Incidence graph]
Let $\mathcal{P}$ be a finite set of points, and let $\mathcal{B}$ be a family
of subsets of $\mathcal{P}$, called \emph{blocks}. The \emph{incidence graph}
of $(\mathcal{P},\mathcal{B})$ is the bipartite graph with one \emph{point vertex}
$v_p$ for each $p \in \mathcal{P}$ and one \emph{block vertex} $u_B$ for each
$B \in \mathcal{B}$. Its edges are precisely the pairs $\{v_p,u_B\}$
for which $p \in B$.
\end{definition}

\begin{figure}[htbp]
\centering
\begin{tikzpicture}[font=\small,x=.62cm,y=.68cm]
  \node[anchor=east] at (-.75,2) {$\Bcal_3$};
  \node[anchor=east] at (-.75,1) {$\Bcal_2$};
  \node[anchor=east] at (-.75,0) {$\Bcal_1$};
  \draw[black!55] (-.44,1.72) rectangle (15.44,2.28);
  \node at (7.5,2) {$\{1,\ldots,16\}$};
  \foreach \j/\a/\b in {0/1/4,1/5/8,2/9/12,3/13/16} {
    \draw[black!55] ({4*\j-.44},.72) rectangle ({4*\j+3.44},1.28);
    \node at ({4*\j+1.5},1) {$\{\a,\ldots,\b\}$};
  }
  \foreach \i in {1,...,16} {
    \draw[black!55] ({\i-1.42},-.28) rectangle ({\i-.58},.28);
    \node[font=\footnotesize] at ({\i-1},0) {$\{\i\}$};
  }
\end{tikzpicture}
\caption{The block hierarchy for $L=3$ and $N=16$.}
\label{fig:block-hierarchy}
\end{figure}
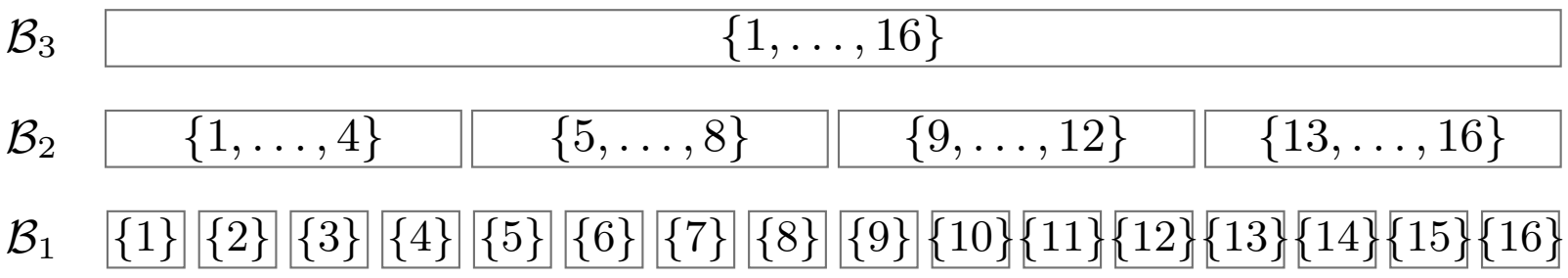

We draw block vertices above point vertices, so each edge joins a point
to a block containing it. Take the point set $\mathcal{P}$ to be $[N]$
and arrange the blocks in a hierarchy of $L$ levels (see
Figure~\ref{fig:block-hierarchy}). At level~1, each point gives rise to a
singleton block. To form the next level, group the blocks of the
current level in consecutive fours (from left to right) and then take the union of each
group.
We write $\mathcal{B}_d$ for the family of blocks at level~$d$ and
$\mathcal{B}$ for the family of all blocks.
\[
  \mathcal{B}_d = \bigl\{\{(j-1)4^{d-1}+1,\dots,j4^{d-1}\} :
    1 \le j \le N/4^{d-1}\bigr\},
  \qquad
  \mathcal{B} = \bigcup_{d=1}^{L} \mathcal{B}_d.
\]
Each $\mathcal{B}_d$ partitions $[N]$ into blocks of size $4^{d-1}$,
so level~$L$ consists of the single block $[N]$. The family $\mathcal{B}$
is \emph{laminar}, meaning that whenever two blocks intersect, one
contains the other.
The four blocks combined to form a block $B$ are its \emph{children}, and $B$
is their \emph{parent}. The \emph{ancestors} of a block $C$ are its parent, its parent's parent, and
so on. Equivalently, they are the blocks $D$ with $C \subsetneq D$ and we call $C$ a \emph{descendant} of $D$.

The graph $G_L$ is the incidence graph of $([N],\mathcal{B})$, so that
\[
  V = \{v_i : i \in [N]\} \,\sqcup \{u_B : B \in \mathcal{B}\},
  \qquad
  E = \bigl\{\{v_i, u_B\} : B \in \mathcal{B},\ i \in B\bigr\}.
\]
Figure~\ref{fig:depth-two} (left) shows $G_2$. All edges have weight one. Each
point belongs to exactly one block at each level, so every point vertex
has degree $L$ and $|E| = LN$. The graph is simple and bipartite, and it is
connected because $u_{[N]}$ is adjacent to every point vertex.

The arrival order follows the levels: first the block vertices at level~1,
then those at level~2, and so on, with blocks ordered from left to right
within each level, and finally $v_1, \dots, v_N$. Thus each block arrives
after its children, and each point vertex arrives after all of its neighbors. For
example, when $L = 2$ the order is
\[
  u_{\{1\}},\, u_{\{2\}},\, u_{\{3\}},\, u_{\{4\}},\quad u_{[4]},\quad
  v_1,\, v_2,\, v_3,\, v_4.
\]

\subsection{Random Edge Colors}
\begin{figure}[htbp]
\centering
\begin{tikzpicture}[font=\small,x=1cm,y=1cm,
  block/.append style={minimum width=6mm,minimum height=6mm},
  element/.append style={minimum size=5mm}]
  \foreach \offset/\suffix in {0/a,6.1/b} {
    \begin{scope}[xshift=\offset cm]
      \node[block,label=above:{$u_{[4]}$}] (top\suffix) at (1.8,2.6) {};
      \foreach \i/\xx in {1/0,2/1.2,3/2.4,4/3.6} {
        \node[block,label=above:{$u_{\{\i\}}$}] (s\i\suffix) at (\xx,1.3) {};
        \node[element,label=below:{$v_{\i}$}] (e\i\suffix) at (\xx,0) {};
      }
    \end{scope}
  }
  \begin{scope}[on background layer]
    \foreach \i in {1,...,4} {\draw[black!55,line width=.8pt] (s\i a)--(e\i a);}
    \draw[black!55,line width=.8pt] (topa) .. controls (-1.4,2.6) and (-1.4,.45) .. (e1a);
    \draw[black!55,line width=.8pt] (topa) .. controls (.15,2.4) and (.15,.45) .. (e2a);
    \draw[black!55,line width=.8pt] (topa) .. controls (3.45,2.4) and (3.45,.45) .. (e3a);
    \draw[black!55,line width=.8pt] (topa) .. controls (5,2.6) and (5,.45) .. (e4a);
    \draw[blueedge] (s1b)--(e1b);
    \draw[blueedge] (s2b)--(e2b);
    \draw[rededge, dashed] (s3b)--(e3b);
    \draw[rededge, dashed] (s4b)--(e4b);
    \draw[blueedge] (topb) .. controls (4.7,2.6) and (4.7,.45) .. (e1b);
    \draw[rededge, dashed] (topb) .. controls (6.25,2.4) and (6.25,.45) .. (e2b);
    \draw[rededge, dashed] (topb) .. controls (9.55,2.4) and (9.55,.45) .. (e3b);
    \draw[blueedge] (topb) .. controls (11.1,2.6) and (11.1,.45) .. (e4b);
  \end{scope}
  \node at (topb) {$+$};
  \foreach \i/\sgn/\tau in {1/+/+,2/-/-,3/+/-,4/-/+} {
    \node at (s\i b) {$\sgn$};
    \node at (e\i b) {$\tau$};
  }
\end{tikzpicture}
\caption{The fixed graph $G_2$ (left) and one sampled coloring (right). The value shown in each vertex of the graph on the right is its hidden label.}
\label{fig:depth-two}
\end{figure}
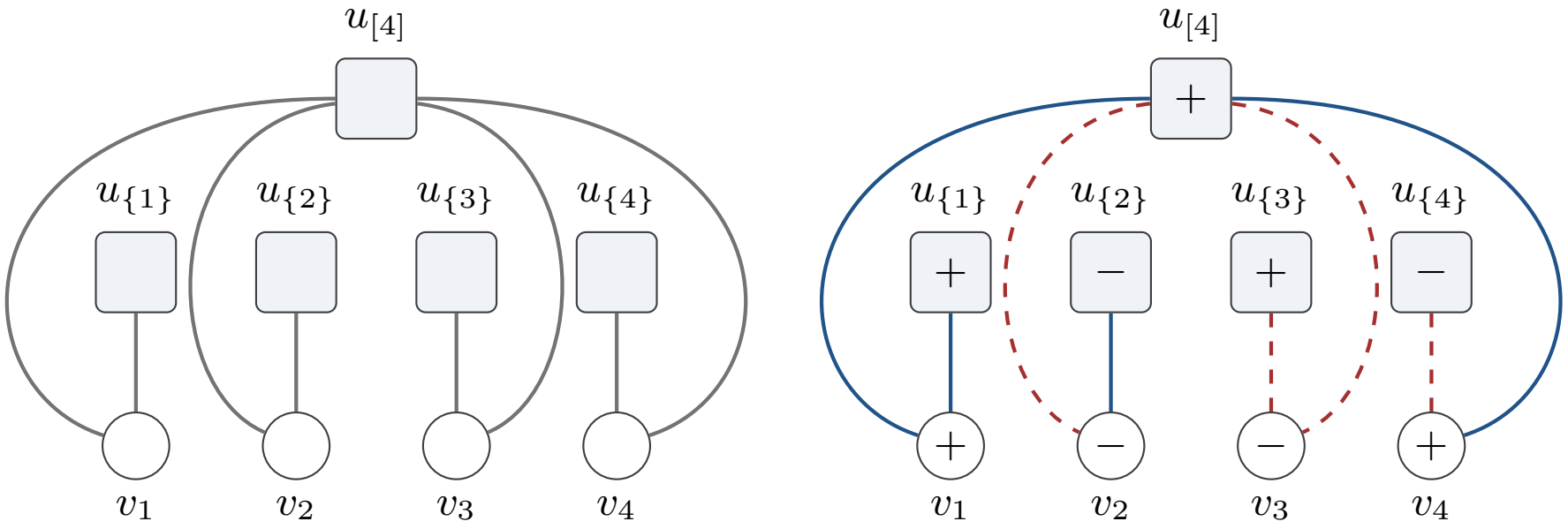

We now define a distribution $\mathcal{D}_L$ over perfectly satisfiable
inputs. Every input in $\mathcal{D}_L$ has the same uncolored graph $G_L$
and the same arrival order stated above, and inputs differ
only in the colors of their edges. To make every input perfectly
satisfiable, we flip an independent fair coin for each vertex, giving a
\emph{hidden (offline) label} $\eta_B \in \{-1,+1\}$ to each block vertex $u_B$ and
$\tau_i \in \{-1,+1\}$ to each point vertex $v_i$. Then, we color each edge so that it's good when both endpoints take their labels as their assigned signs:
\[
  \mathrm{color}(u_B v_i) =
  \begin{cases}
    \text{blue}, & \eta_B = \tau_i,\\
    \text{red},  & \eta_B \neq \tau_i.
  \end{cases}
\]
Figure~\ref{fig:depth-two} (right) shows one sample for $L = 2$.

The offline labels are chosen before the online algorithm starts and remain hidden from the algorithm throughout. We emphasize that the \emph{labels} are not to be confused with the algorithm's \emph{(online) signs} $x_v$.

\begin{samepage}
\begin{lemma}\label{lem:satisfiable}
Every input $I$ in the support of $\mathcal{D}_L$ is
perfectly satisfiable, so $\OPT(I) = LN$.
\end{lemma}

\begin{proof}
Assign $x_{u_B}=\eta_B$ and $x_{v_i}=\tau_i$. By the coloring rule,
the endpoint signs agree on every blue edge and differ on every red
edge. Hence all $LN$ edges are good.
\end{proof}
\end{samepage}

This completes the construction of $\mathcal{D}_L$.

\begin{figure}[ht]
  \centering
  \begin{tikzpicture}[
      block/.style={draw, rectangle, minimum size=6mm, fill=gray!10},
      elem/.style={draw, circle, minimum size=6mm},
      blueedge/.style={draw=blue!60!black, thick},
      rededge/.style={draw=red!70!black, thick, dashed}, 
    ]
    \node[elem,  label=left:$v_1$]  (v1) at (0,0)    {};
    \node[block, label=above:$u_{\{1,2,3,4\}}$] (uA) at (2,1.2)  {};
    \node[elem,  label=right:$v_2$] (v2) at (4,0)    {};
    \node[block, label=below:$u_{[16]}$] (uR) at (2,-1.2) {};
    \draw[blueedge] (v1) -- (uA);
    \draw[blueedge] (uA) -- (v2);
    \draw[blueedge] (v2) -- (uR);
    \draw[rededge]  (uR) -- (v1);
  \end{tikzpicture}
  \caption{A $4$-cycle in $G_3$.
    With three blue edges and one red edge, no assignment of signs makes
    all four edges good.}
  \label{fig:odd-cycle}
\end{figure}
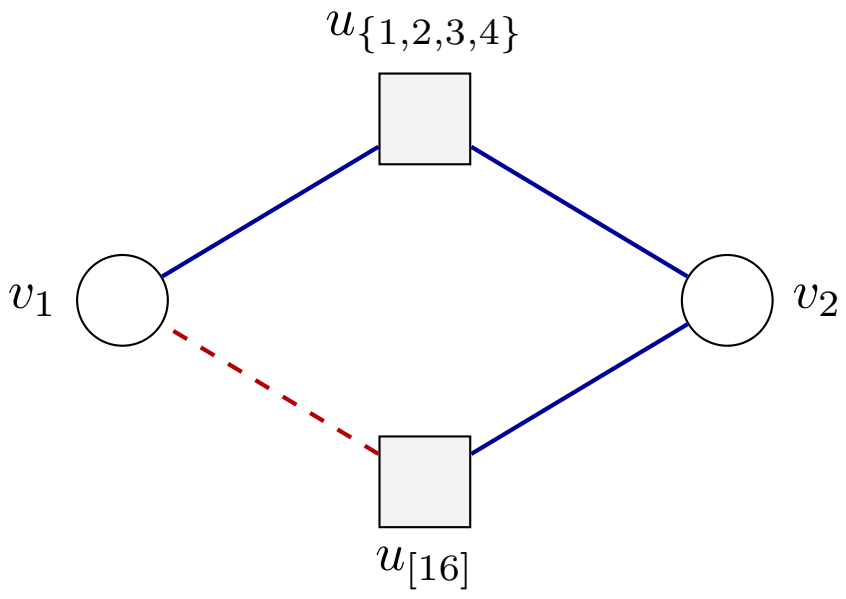

\begin{remark}
  We want every input to be perfectly satisfiable, and coloring each edge
  of $G_L$ independently at random need not achieve this. For example, $G_3$ contains the $4$-cycle shown in
Figure~\ref{fig:odd-cycle}, and if an independent coloring makes three of
its edges blue and one red, no assignment of signs makes all four edges
good.
\end{remark}

\section{Analysis of the Hard Distribution}\label{sec:analysis}

By Yao's principle, it suffices to bound deterministic algorithms on inputs drawn from
$\mathcal{D}_L$. For an online MaxCC algorithm $A$ and an input $I$, recall that $P_A(I)$ is the
total weight of good edges in the partition produced by $A$. When
$\mathrm{OPT}(I)>0$, write $p(A,I)=P_A(I)/\mathrm{OPT}(I)$.

\begin{lemma}[Yao's principle {\cite{Yao}}]\label{lem:yao}
Let $\mathcal I$ be a finite set of inputs with positive optimum, let
$\mathcal D$ be a distribution over $\mathcal I$, and let $\mathcal A$
be the set of deterministic online algorithms. View a randomized online algorithm as a distribution over $\mathcal{A}$. For every randomized online
algorithm $A$, we have
\[
  \min_{I\in\mathcal I} \E\bigl[p(A,I)\bigr]
  \le
  \sup_{\ALG\in\mathcal A} \E_{I\sim\mathcal D}\bigl[p(\ALG,I)\bigr],
\]
where the expectation on the left is over $A$'s random choices.
\end{lemma}

By Lemma~\ref{lem:satisfiable}, every input drawn from $\mathcal D_L$ has optimum $LN$. We show that
\begin{equation}\label{eq:det-bound}
  \sup_{\ALG \in \mathcal{A}} \mathbb{E}_{I \sim \mathcal{D}_L}\bigl[p(\ALG,I)\bigr]
    \le \frac12 + \frac{\sqrt3}{2\sqrt L}.
\end{equation}

Applying Lemma~\ref{lem:yao} for each $L$ and letting $L$ tend to infinity
gives $\rho(A)\le \frac12$ for every randomized online algorithm $A$.

For the rest of this section, fix $L$ and a deterministic online algorithm
$\ALG$. Let
\[
  \Omega = \{-1,+1\}^{\mathcal{B}} \times \{-1,+1\}^{[N]}
\]
be the set of all choices of the hidden labels, equipped with the uniform distribution. All
random variables below are functions of the labels, and all expectations
are over them. The algorithm may depend on $\mathcal{D}_L$, and it may know
the uncolored graph, the arrival order, and that the input is perfectly
satisfiable.

The proof has three steps. In Section~\ref{sec:payoff} we write the payoff in terms of
$y_B \in \{-1,+1\}$ which records whether the algorithm's sign at each
block vertex $u_B$ agrees with its label. This reduces the problem
to bounding a sum of squares.
In Section~\ref{sec:switch} we show
$\mathbb{E}[y_C y_{C'}] = 0$ for distinct blocks $C, C'$ at the same
level. In Section~\ref{sec:sumsq} we combine the two to bound the sum of squares by
$3LN$, which proves~\eqref{eq:det-bound} and hence Theorem~\ref{thm:cc-main}.

\newpage

\subsection{Counting Good Edges}\label{sec:payoff}

Let us begin by describing what happens when a point vertex $v_i$
arrives. At that instant all of its neighbors, namely the $L$ block vertices
$u_B$ with $i \in B$ (one at each level), have already been assigned a sign.
For each block $B$ we define
\[ y_B = \eta_B\, x_{u_B},\]
which is $+1$ if the algorithm's sign at $u_B$ agrees with the hidden label
of $u_B$, and $-1$ otherwise.

Each $y_B$ is a random variable on $\Omega$ (that the algorithm cannot compute) and we use them only in the analysis. Since $\ALG$ is deterministic,
the sign $x_{u_B}$ is determined by the colors revealed up to and
including the arrival of $u_B$.

Fix a block $B$ containing $i$, and consider the edge $\{u_B, v_i\}$.
Encode each edge's color as a sign, blue as $+1$ and red as $-1$. Then an
edge is good in ALG's partition exactly when the product of the signs ALG
assigns to its endpoints equals its color. By construction, the color of
$\{u_B, v_i\}$ is encoded as $\eta_B\tau_i$, which gives
\begin{equation}\label{eq:good-edge}
  \{u_B,v_i\}\text{ is good in }\ALG\text{'s assignment}
  \iff x_{u_B}x_{v_i} = \eta_B\tau_i
  \iff y_B = \tau_i x_{v_i}.
\end{equation}

In other words, when $v_i$ arrives, choosing its sign amounts to choosing
$\tau_i x_{v_i} \in \{-1,+1\}$, and the good edges at $v_i$ are exactly those
to blocks $B$ with $y_B$ equal to this value. Let
\[
  h_i = \sum_{B \ni i} y_B \;= \; \#\{B \ni i : y_B = +1\} - \; \#\{B \ni i : y_B = -1\}
\]
denote the sum over the $L$ blocks containing $i$. Exactly $\tfrac{L+h_i}{2}$ of the votes at $v_i$ go one way and $\tfrac{L-h_i}{2}$ the other, so whichever sign $v_i$ receives, at most $\tfrac{L+|h_i|}{2}$ of its edges are good. Every edge of
$G_L$ has exactly one point vertex endpoint, so summing over the elements gives
\begin{equation}\label{eq:payoff-h}
  P_{\ALG}(I) \le \frac{LN}{2} + \frac12 \sum_{i=1}^{N} |h_i|.
\end{equation}

Intuitively, flipping an independent fair coin at each vertex would attain $LN/2$ in expectation. At each point vertex $v_i$, siding with the majority of the votes can add at most $|h_i|/2$ to this. We show that in our hard distribution, the majority at a typical point vertex wins by only $O(\sqrt L)$ of its $L$ votes. Hence $\mathbb{E}\bigl[\sum_i |h_i|\bigr] = O(\sqrt L\,N)$, which is negligible compared to the $LN$ edges.

Taking expectations in~\eqref{eq:payoff-h} and dividing by $\mathrm{OPT}(I) = LN$ (Lemma~\ref{lem:satisfiable}) gives
\[
  \mathbb{E}\bigl[p(\ALG,I)\bigr]
  \le \frac12 + \frac{1}{2LN}\,\mathbb{E}\Bigl[\sum_{i=1}^{N} |h_i|\Bigr].
\]
To bound the last term, we pass to squares:
\[
  \mathbb{E}\Bigl[\sum_{i=1}^{N} |h_i|\Bigr]
  \;\le\; \sqrt{N}\,\mathbb{E}\Bigl[\sqrt{\textstyle\sum_{i=1}^{N} h_i^2}\Bigr]
  \;\le\; \sqrt{N}\,\sqrt{\mathbb{E}\Bigl[\sum_{i=1}^{N} h_i^2\Bigr]},
\]
where the first inequality is Cauchy--Schwarz and the second is
Jensen's inequality. Hence it suffices to show that
\begin{equation}\label{eq:sumsq-goal}
  \mathbb{E}\Bigl[\sum_{i=1}^{N} h_i^2\Bigr] \le 3LN,
\end{equation}
since then the right-hand side is at most
$\frac12 + \frac{\sqrt N\sqrt{3LN}}{2LN} = \frac12 + \frac{\sqrt3}{2\sqrt L}$,
which is~\eqref{eq:det-bound}.

\subsection{Same-Level Cancellation}\label{sec:switch}

The algorithm can use all of its observations when assigning a block vertex, so the values $y_B$ need not be independent. In this subsection we show that blocks at the same level are nevertheless uncorrelated. This is what Section~\ref{sec:sumsq} needs: there we consider sums $\sum_C y_C$ over all blocks $C$ at one level inside a block $B$. Squaring such a sum gives the terms $y_C^2 = 1$ and the cross terms $y_C y_{C'}$. We show the cross terms have expectation zero, thus the expected square is simply the number of blocks in the sum.

The idea is to use a symmetry of the hidden labels. For a block $C$, we construct a map $\theta_C\colon\Omega\to\Omega$, which we call the \emph{switch at $C$}, such that
\begin{itemize}
  \item $\theta_C$ preserves the uniform distribution on $\Omega$,
  \item $\theta_C$ flips the sign of $y_C$, and
  \item $\theta_C$ leaves $y_{C'}$ unchanged for every other block $C'$ at the same level.
\end{itemize}
Then $y_C y_{C'}$ has the same expectation as its negative, so its expectation is zero.

\begin{lemma}[Same-level cancellation]\label{lem:switching}
  If $C$ and $C'$ are distinct blocks at the same level, then
  $\mathbb{E}[y_C\, y_{C'}] = 0$.
\end{lemma}

\begin{proof}
  Define $\theta_C \colon \Omega \to \Omega$ by reversing all hidden labels
  inside $C$:
  \begin{equation}\label{eq:switch}
    (\eta_D \circ \theta_C)(\omega) =
    \begin{cases}
      -\eta_D(\omega), & D \subseteq C,\\
      \eta_D(\omega),  & D \not\subseteq C,
    \end{cases}
    \qquad
    (\tau_i \circ \theta_C)(\omega) =
    \begin{cases}
      -\tau_i(\omega), & i \in C,\\
      \tau_i(\omega),  & i \notin C.
    \end{cases}
  \end{equation}
  Flipping the same labels a second time yields the original labeling,
so $\theta_C$ is a bijection on $\Omega$. Thus, if $\omega$ is chosen
uniformly from $\Omega$, then $\theta_C(\omega)$ is uniform as well.

If $D\subseteq C$, the switch flips both labels on every edge incident
to $u_D$. Labels that agreed still agree, and labels that differed still
differ. If $D\cap C=\emptyset$, both labels on each edge retain their
original values. In either case, every edge at $u_D$ keeps its color. By laminarity, the only remaining possibility is
  $C \subsetneq D$, that is, $D$ is an ancestor of $C$. In this case $\eta_D$
  is unchanged, and precisely the edges to point vertices \(v_i\) with \(i \in C\) change color. Thus
  the changed edges are exactly
  \begin{equation}\label{eq:changed}
    \bigl\{\{u_D, v_i\} : C \subsetneq D,\ i \in C\bigr\}.
  \end{equation}

  Suppose $C\in\mathcal{B}_k$. Every edge that changes color joins the
block vertex of an ancestor of $C$ to a point vertex. Both
endpoints arrive after the last block vertex at level $k$. Thus, through
the end of level $k$, each arriving vertex reveals the same neighbors
and edge colors under $\omega$ and $\theta_C(\omega)$, including the
colors of edges to future vertices. Since the algorithm is deterministic,
it assigns the same sign to each block vertex at levels $1,\ldots,k$
in both runs.

Equation \eqref{eq:switch} gives $\eta_C \circ \theta_C =
-\eta_C$, and $x_{u_C}$ is unchanged because $C$ is at level $k$. Hence
\[
  y_C \circ \theta_C
  = (\eta_C \circ \theta_C)\,(x_{u_C} \circ \theta_C)
  = (-\eta_C)\, x_{u_C}
  = -y_C.
\]
The blocks of $\mathcal{B}_k$ partition $[N]$, so $C'$ is disjoint from $C$
and in particular $C' \not\subseteq C$. Thus $\eta_{C'}$ is unchanged, and
$x_{u_{C'}}$ is unchanged because $C'$ is also at level $k$. Hence
\[
  y_{C'} \circ \theta_C
  = (\eta_{C'} \circ \theta_C)\,(x_{u_{C'}} \circ \theta_C)
  = \eta_{C'}\, x_{u_{C'}}
  = y_{C'}.
\]

Since $\omega$ and $\theta_C(\omega)$ are both uniform on $\Omega$, we get
$\mathbb{E}[y_C y_{C'}] = \mathbb{E}[(y_C y_{C'}) \circ \theta_C]
= -\mathbb{E}[y_C y_{C'}]$, so $\mathbb{E}[y_C y_{C'}] = 0$, as required. 
\end{proof}

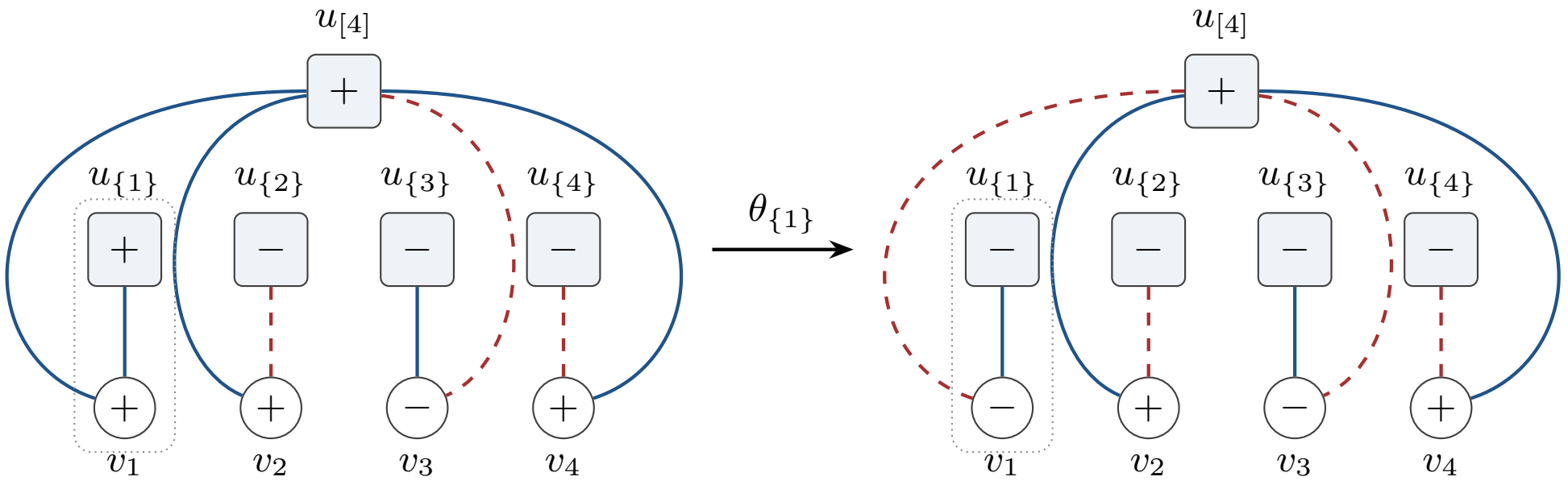
\begin{figure}[t]
\centering
\begin{tikzpicture}[font=\small,x=1cm,y=1cm,
  block/.append style={minimum width=6mm,minimum height=6mm},
  element/.append style={minimum size=5mm},
  dashed red/.style={rededge,dashed}]

  \foreach \offset/\panel/\firstsign/\firstedge in
    {0/left/+/blueedge,7.2/right/-/dashed red} {
    \begin{scope}[xshift=\offset cm]
      \node[block,label=above:{$u_{[4]}$}] (top-\panel) at (1.8,2.6) {$+$};
      \foreach \i/\xx/\etaval/\tauval in
        {1/0/\firstsign/\firstsign,2/1.2/-/+,3/2.4/-/-,4/3.6/-/+} {
        \node[block,label=above:{$u_{\{\i\}}$}] (s\i-\panel)
          at (\xx,1.3) {$\etaval$};
        \node[element,label=below:{$v_{\i}$}] (v\i-\panel)
          at (\xx,0) {$\tauval$};
      }
    \end{scope}

    \begin{scope}[on background layer]
      \begin{scope}[xshift=\offset cm]
        \draw[blueedge]   (s1-\panel)--(v1-\panel);
        \draw[dashed red] (s2-\panel)--(v2-\panel);
        \draw[blueedge]   (s3-\panel)--(v3-\panel);
        \draw[dashed red] (s4-\panel)--(v4-\panel);

        \draw[\firstedge] (top-\panel)
          .. controls (-1.4,2.6) and (-1.4,.45) .. (v1-\panel);
        \draw[blueedge] (top-\panel)
          .. controls (.15,2.4) and (.15,.45) .. (v2-\panel);
        \draw[dashed red] (top-\panel)
          .. controls (3.45,2.4) and (3.45,.45) .. (v3-\panel);
        \draw[blueedge] (top-\panel)
          .. controls (5,2.6) and (5,.45) .. (v4-\panel);
      \end{scope}
    \end{scope}

    \node[draw=black!45,densely dotted,rounded corners,
      fit=(s1-\panel)(v1-\panel),inner sep=3pt] {};
  }

  \draw[-{Stealth[length=2mm]},thick]
    (4.82,1.3)--(5.98,1.3) node[midway,above] {$\theta_{\{1\}}$};
\end{tikzpicture}
\caption{The graph $G_2$ before and after the switch at $C=\{1\}$.
The switch reverses the hidden labels $\eta_{\{1\}}$ and $\tau_1$,
so only the edge from $u_{[4]}$ to $v_1$ changes color.}
\label{fig:switch}
\end{figure}

\subsection{Finalizing the Analysis}\label{sec:sumsq}

We now prove~\eqref{eq:sumsq-goal}. Recall that $h_i = \sum_{B \ni i} y_B$, where the sum is over the $L$ blocks containing $i$, one at each level. In the expansion of $h_i^2$, each block $B$ containing $i$ contributes
$y_B^2 = 1$, and each pair of blocks $C$ and $B$ with
$i \in C \subsetneq B$ contributes a cross term $2y_Cy_B$. Since the votes from $u_C$ and $u_B$ at $v_i$ are $\tau_i y_C$ and $\tau_i y_B$, the cross term $y_C y_B$ is $+1$ exactly when these two votes agree. Thus $\sum_i h_i^2$ is large only if the algorithm makes the votes from different levels agree.

We group the cross terms by their upper block. For a block $B$, let
\[
  Y_{<B} = \sum_{C \subsetneq B} |C|\, y_C
         = \sum_{i \in B}\ \sum_{\substack{C \subsetneq B\\ i \in C}} y_C,
\]
where the sum is over all descendants $C$ of $B$. Each $y_C$ is weighted by $|C|$ because the cross term $y_C y_B$ arises once for each point $i \in C$. For a singleton block, $Y_{<B} = 0$. 

\begin{lemma}\label{lem:identity}
  For every labeling, $\sum\limits_{i=1}^{N} h_i^2 = LN + 2\sum\limits_{B \in \mathcal{B}} y_B\, Y_{<B}$.
\end{lemma}

\begin{proof}
  Fix a point $i$. We have $h_i^2 = L + 2 \sum\limits_{i \in C \subsetneq B} y_C\, y_B$.  Summing over $i$,
  
  $\sum\limits_{i=1}^{N} h_i^2 = LN + 2 \sum\limits_{B} y_B \sum\limits_{i \in B}\ \sum\limits_{i \in C \subsetneq B} y_C = LN + 2 \sum\limits_{B} y_B\, Y_{<B}$ as desired.
\end{proof}

Since \(y_B Y_{<B} \leq |Y_{<B}|\), it suffices to bound
\(\mathbb{E}[|Y_{<B}|]\) for each block \(B\).

\begin{lemma}\label{lem:TB}
  For every block $B$, $\mathbb{E}[|Y_{<B}|] < |B|$.
\end{lemma}

\begin{proof}
  Let $B \in \mathcal{B}_d$. For $1 \le j \le d-1$, the descendants of $B$
  at level $d-j$ are $4^j$ blocks, each of size $|B|/4^j$. Grouping the terms
  of $Y_{<B}$ by level gives
  \[
    Y_{<B} = \sum_{j=1}^{d-1} \frac{|B|}{4^j}\, S_j,
    \qquad \text{where } 
    S_j = \sum_{\substack{C \subseteq B\\ C \in \mathcal{B}_{d-j}}} y_C.
  \]
  Each $S_j$ is a sum of $4^j$ values $\pm 1$ at the same level. When we
  expand its square, every term $y_C^2$ equals $1$, and every cross term
  $y_C\, y_{C'}$ with $C \ne C'$ has expectation zero by
  Lemma~\ref{lem:switching}. Hence $\mathbb{E}[S_j^2] = 4^j$, and Jensen's
  inequality gives
  $\mathbb{E}[|S_j|] \le (\mathbb{E}[S_j^2])^{1/2} = 2^j$. It follows that
  \[
    \mathbb{E}[|Y_{<B}|]
    \le \sum_{j=1}^{d-1} \frac{|B|}{4^j}\, \mathbb{E}[|S_j|]
    \le |B| \sum_{j=1}^{d-1} 2^{-j}
    < |B|. \qedhere
  \] 
\end{proof}

Taking expectations in Lemma~\ref{lem:identity}, and using
$y_B Y_{<B} \le |Y_{<B}|$ and Lemma~\ref{lem:TB}, we obtain
\[
  \mathbb{E}\Bigl[\sum_{i=1}^{N} h_i^2\Bigr]
  = LN + 2 \sum_{B} \mathbb{E}[y_B Y_{<B}]
  \le LN + 2 \sum_{B} \mathbb{E}[|Y_{<B}|]
  \le LN + 2 \sum_{B} |B|.
\]
Each level partitions $[N]$, so the sizes of the blocks at one level add up
to $N$, and $\sum_B |B| = LN$. Therefore
$\mathbb{E}\bigl[\sum_i h_i^2\bigr] \le 3LN$, which is~\eqref{eq:sumsq-goal}.
By Section~\ref{sec:payoff}, this proves equation~\eqref{eq:det-bound}.

\bigskip
\begin{proof}[Proof of Theorem~\ref{thm:cc-main}]
  Let $A$ be a randomized online algorithm. By~\eqref{eq:det-bound} and
  Lemma~\ref{lem:yao} applied to $\mathcal{D}_L$, some input $I_L$ in the
  support of $\mathcal{D}_L$ satisfies
  $\mathbb{E}[p(A, I_L)] \le \frac12 + \frac{\sqrt{3}}{2\sqrt{L}}$. Hence
  $\rho(A) \le \frac12 + \frac{\sqrt{3}}{2\sqrt{L}}$ for every $L$, and so
  $\rho(A) \le \frac12$. Each input $I_L$ is perfectly satisfiable by
  Lemma~\ref{lem:satisfiable}, and its graph $G_L$ is connected, simple,
  unweighted, and bipartite. All inputs in $\mathcal{D}_L$ share the same
  uncolored graph and arrival order, so the bound holds even if the
  algorithm knows these in advance, together with the fact that the input is
  perfectly satisfiable.

  Conversely, assigning each vertex an independent uniformly random sign
  makes each edge good with probability $1/2$. This algorithm therefore has
  expected payoff $W/2 \ge \mathrm{OPT}(I)/2$ on every input $I$.
\end{proof}

The same analysis works for any integer branching factor $r \ge 2$.
With $N = r^{L-1}$, the bound in (\ref{eq:sumsq-goal}) becomes
$(1 + 2/(\sqrt{r}-1))LN$.

\medskip
\section{Conclusion and Open Problems}

We considered randomized online MAX-SAT with full clause information,
where each arriving variable reveals the full contents of every clause
in which it appears. We showed that $3/4$ is the optimal competitive
ratio under adversarial arrivals.

We call attention to some open problems. Namely,

\begin{itemize}
    \item In the \emph{Random Order Model} (ROM), the variables of a
    fixed formula arrive in a uniformly random order. Can a randomized
    algorithm achieve a competitive ratio greater than $3/4$ in ROM
    with full clause information? 

    \bigskip

    \item One can also ask what priority algorithms~\cite{BorodinNielsenRackoff}
 achieve with full clause information. Yung~\cite{Yung2011} gives a $5/6$
upper bound for deterministic adaptive priority algorithms.  Can a (fixed or adaptive) deterministic priority algorithm
    achieve a $3/4$ approximation? Can a randomized priority
    algorithm achieve an approximation ratio greater than $3/4$?
\end{itemize}

\medskip

When asked to investigate the above open problems, ChatGPT Astra 6.3
claimed that a randomized online algorithm with full clause
information can achieve a competitive ratio of $3/4 + 10^{-78}$
in ROM. Astra also proposed a deterministic adaptive priority
algorithm achieving an approximation ratio of $0.7295$ in
Input Model~1. We have not independently verified either claim.
 
\newpage

\newpage

\bibliography{references}

\end{document}